\documentclass[lettersize,journal]{IEEEtran}
\usepackage{amsmath,amsfonts}

\usepackage{array}
\usepackage[caption=false,font=normalsize,labelfont=sf,textfont=sf]{subfig}
\usepackage{textcomp}
\usepackage{xcolor}
\usepackage[normalem]{ulem}
\usepackage{stfloats}
\usepackage{url}
\usepackage{verbatim}
\usepackage{graphicx}
\usepackage{balance}
\usepackage{cite}
\usepackage{booktabs}
\usepackage[T1]{fontenc}
\usepackage{comment}
\usepackage[ruled,vlined]{algorithm2e}
\usepackage{multirow}
\usepackage{makecell}
\newcommand{\revision}[1]{\textcolor{black}{#1}}
\usepackage{etoolbox}

\newcommand{\revisedrefs}{}
\listadd{\revisedrefs}{liu2024kan}
\listadd{\revisedrefs}{fang2025kaa}
\listadd{\revisedrefs}{velickovic2017graph}
\listadd{\revisedrefs}{zhou2021hierarchical}
\listadd{\revisedrefs}{9471816}
\listadd{\revisedrefs}{11670025}

\makeatletter
\pretocmd{\@bibitem}{\normalcolor}{}{}
\apptocmd{\@bibitem}{%
  \ifinlist{#1}{\revisedrefs}
    {\color{black}}{\normalcolor}
}{}{}

\pretocmd{\@lbibitem}{\normalcolor}{}{}
\apptocmd{\@lbibitem}{%
  \ifinlist{#2}{\revisedrefs}
    {\color{black}}{\normalcolor}
}{}{}

\makeatother

\begin{document}

\title{EGAT-KAN: Edge-Aware Graph Attention Kolmogorov-Arnold
Network for Intrusion Detection}

\author{Devashish~Chaudhary, Sutharshan~Rajasegarar, and~Shiva Raj Pokhrel

\thanks{D.~Chaudhary, S.~Rajasegarar, S.~R.~Pokhrel are with the School of IT, Deakin University, Geelong, Australia. Emails: s224281473@deakin.edu.au, sutharshan.rajasegarar@deakin.edu.au, shiva.pokhrel@deakin.edu.au}
}

\maketitle

\begin{abstract}
As large-scale and dynamic IoT networks continue to grow, detecting malicious network activity remains challenging because attacks are often expressed through patterns of related communications rather than isolated flows. Many existing intrusion detection methods treat flows independently and therefore overlook inter-device dependencies that characterize botnet coordination, scanning, lateral movement, and other IoT threats. We present EGAT-KAN, an edge-aware graph attention model for \revision{classifying network flows as normal or attack traffic, representing} endpoints as nodes and network flows as edges in a multi-edge communication graph. The proposed framework \revision{employs a Kolmogorov-Arnold Network (KAN) for nonlinear, edge-conditioned attention scoring, enabling the adaptive aggregation of flow attributes into contextual endpoint representations.} This design allows the model to reason over both structural context and communication semantics when classifying each flow as benign or an attack. We evaluate EGAT-KAN on \revision{nine} public IoT and network-flow intrusion detection datasets and compare it with representative graph-based baselines. \revision{Experimental results show that EGAT-KAN matches or outperforms the strongest baseline on seven of the nine datasets for each of macro-F1 and AUROC, and on all nine for AUPRC, demonstrating competitive detection performance across diverse network traffic environments. Robustness analyses under feature obfuscation and topology perturbation further highlight the complementary roles of flow attributes and communication context, with their relative influence varying across datasets.}

\end{abstract}


\section{Introduction}

Internet of Things (IoT) networks consist of heterogeneous devices that continuously communicate with gateways, cloud services, peer devices, and external hosts. In such environments, malicious activity is often not evident from a single flow. A short connection, DNS request, or low-volume packet burst may appear benign in isolation, but may become suspicious when it is part of scanning, botnet coordination, command-and-control communication, or lateral movement~\cite{10.1145/3588771,khoury2024jbeil}. Moreover, adaptive adversaries can modify packet rates, byte volumes, or timing characteristics to make malicious flows resemble benign traffic~\cite{9311132}. This motivates two key questions for IoT intrusion detection: \emph{when is a flow malicious because of its communication context?} \emph{Can a detector remain reliable when flow-level statistics are obfuscated?}

These questions are critical because IoT attacks often form relational patterns beyond simple one-to-one communication~\cite{9585043}. For example, an infected camera may scan many local devices before contacting a command-and-control server, while a botnet may generate many low-volume flows that collectively form a coordinated many-to-one or many-to-many attack structure~\cite{10283893,9090824}. Therefore, the security meaning of a flow depends not only on its packet counts, byte volume, protocol, or duration, but also on \emph{who communicates with whom} and how that communication is embedded in the network.

Existing intrusion detection methods only partially address this challenge. Signature-based and classical machine learning methods remain useful for known attacks but typically rely on handcrafted features and treat flows as independent records~\cite{rajendran2019detection,rajasegarar2010centered,liao2013intrusion}. Deep learning models reduce manual feature engineering, but many flow-based detectors still ignore inter-device dependencies. Graph neural networks (GNNs) offer a natural alternative for IoT anomaly detection by representing devices or endpoints as nodes and their communication or structural connections as edges~\cite{wu2020comprehensive,zhou2021hierarchical,9471816,11670025}. Recent edge-aware GNN-based IDS methods directly model flow-level information, but their attention or message-passing functions are often based on linear projections or shallow neural scoring~\cite{altaf2023new}. Such formulations may limit their ability to capture nonlinear interactions among the source endpoint, destination endpoint, and flow attributes, which are critical for detecting context-dependent IoT attacks. In addition, most existing studies report predictive accuracy under standard test conditions but provide limited analysis of whether the learned decisions depend mainly on flow-level features or on structural communication patterns. This makes it difficult to assess robustness when adversaries modify observable traffic statistics while preserving the underlying attack relationships.

\revision{To address these challenges, we propose \textbf{EGAT-KAN}, an edge-aware graph attention framework for IoT intrusion detection. The underlying motivation is to investigate whether more flexible nonlinear transformations can improve the weighting of flow messages during neighborhood aggregation and the subsequent classification of network flows. To this end, EGAT-KAN incorporates KANs at two stages: attention scoring and edge classification. The former determines the relative importance of outgoing flows in constructing endpoint representations, while the latter integrates these representations with individual flow attributes to make flow-level predictions.}

\revision{Beyond architectural design, an important consideration is how the availability of communication context influences detection when individual traffic attributes are modified. We therefore extend our evaluation beyond conventional detection benchmarks to examine the sensitivity of EGAT-KAN to feature obfuscation and changes in graph connectivity. This provides a broader assessment of the model's detection capabilities and its dependence on flow-level and relational information.}

The main contributions of this work are as follows:
\begin{itemize}

\item We \revision{develop} EGAT-KAN, an edge-aware graph attention \revision{architecture} that \revision{employs KANs for nonlinear attention scoring and contextual edge classification on directed multi-edge communication graphs.}

\item \revision{We investigate the robustness of EGAT-KAN under controlled feature obfuscation and graph topology perturbation, complemented by comparisons with conventional flow-based classifiers to examine the complementary roles of flow attributes and communication context in intrusion detection.}

\item We conduct \revision{a comprehensive} empirical evaluation across \revision{nine} public IoT and \revision{network} intrusion detection benchmarks against \revision{established} graph-based \revision{methods}.

\end{itemize}

\section{Related Work}

Traditional intrusion detection methods based on classical machine learning, \revision{including} random forests, decision trees, and support vector machines, have been widely studied for network security. Although effective in \revision{various} settings, these methods \revision{typically operate on individual flow records} and may struggle \revision{with evolving traffic characteristics}~\cite{ahmad2021network}. \revision{Deep learning approaches enable automated representation learning, but flow-based formulations do not explicitly incorporate communication relationships between network endpoints}~\cite{wu2020network}.

Graph neural networks (GNNs) \revision{provide an alternative} by representing network entities and \revision{their interactions} as graph-structured data~\cite{wu2020comprehensive}. \revision{E-GraphSAGE~\cite{lo2022graphsage} incorporates edge attributes into graph-based intrusion detection, enabling flow-level classification using endpoint representations. NE-GConv~\cite{altaf2023ne} develops a lightweight node-edge convolutional architecture, while EMA-IDS~\cite{deng2025edge} employs attention-based aggregation to model communication context. Related studies have also explored self-supervised graph representation learning for network flows~\cite{XU2024110495}. These approaches demonstrate the potential of graph-based intrusion detection, while differing in their representation learning strategies and aggregation mechanisms.}

\revision{The use of edge features and nonlinear attention functions has also been investigated in the broader graph learning literature. Early work on edge-aware GNNs demonstrated how multidimensional edge attributes could be incorporated into graph representation learning~\cite{Gong_2019_CVPR}. Kolmogorov-Arnold Networks (KANs) offer an alternative to conventional MLP transformations through learnable univariate functions~\cite{liu2024kan}, and subsequent studies have extended KANs to graph learning~\cite{kiamari2024gkan}. More recently, Kolmogorov-Arnold Attention (KAA) was introduced to incorporate KAN-based functions into attention scoring for graph neural networks~\cite{fang2025kaa}. In the intrusion detection domain, GraphKAN combines graph attention with a downstream KAN classifier for smart-grid security~\cite{wu2025graph}.}

\revision{Building upon these developments, EGAT-KAN employs KANs for both edge-conditioned attention scoring and contextual flow classification. Unlike GraphKAN, which uses graph attention for representation extraction followed by KAN-based classification, EGAT-KAN applies KAN-based scoring directly to flow-message weighting. The resulting endpoint representations are combined with individual edge attributes for flow-level predictions on directed multi-edge communication graphs. This dual-stage design enables nonlinear, feature-dependent attention weighting and contextual edge classification within a unified framework, allowing the model to exploit both individual traffic characteristics and endpoint-associated communication information.}

\section{Methodology}

In this section, we describe our proposed methodology in detail. We provide a comprehensive overview of our proposed method and algorithm.

\revision{Graph Attention Networks (GATs)} have become a prominent deep learning approach for graph-structured data, efficiently capturing node representations through attention mechanisms~\cite{velickovic2017graph}. \revision{Graph Convolutional Networks (GCNs) typically use degree-normalized aggregation without learned neighbor-specific attention weights.} which may not always capture the varying significance of relationships in real-world graph data. GATs extend GCNs by dynamically assigning attention coefficients to neighboring nodes, enabling the model to adaptively weigh their contributions based on learned relevance. 

Mathematically, GATs operate on a graph \( G = (V, E) \), where \( V \) is the set of nodes and \( E \) is the set of edges. Each node \( i \) is associated with an input feature vector \( h_i \in \mathbb{R}^F \), where \( F \) is the dimensionality of the feature space. The features are transformed using a learnable weight matrix \( W \in \mathbb{R}^{F' \times F} \), resulting in \( h_i' = Wh_i \), where \( F' \) is the dimensionality of the output feature space. For a node \( i \), its neighborhood \( \mathcal{N}(i) \) includes itself and its neighbors. To determine the importance of each neighbor \( j \) to node \( i \), attention coefficients \( e_{ij} \) are computed using $e_{ij} = \text{LeakyReLU}\left(a^\top \left[h_i' || h_j'\right]\right)$, where \( || \) denotes concatenation, \( a \in \mathbb{R}^{2F'} \) is a learnable vector, and LeakyReLU is an activation function with a small negative slope. These coefficients are normalized using the softmax function:
\[
\alpha_{ij} = \frac{\exp(e_{ij})}{\sum_{k \in \mathcal{N}(i)} \exp(e_{ik})},
\]
where \( \alpha_{ij} \) represents the normalized importance of node \( j \) to node \( i \). Finally, each node aggregates information from its neighbors through a weighted sum:
\[
h_i'' = \sigma\left(\sum_{j \in \mathcal{N}(i)} \alpha_{ij} h_j'\right),
\]
where \( \sigma \) is a non-linear activation function, such as ReLU. This process enables GATs to adaptively focus on the most relevant neighbors, enhancing their ability to learn node representations in graph-structured data.
\subsection{Proposed EGAT-KAN Framework}

In our approach, \revision{attention coefficients are computed using a KAN-based scoring function applied to projected node and edge features, following the principles of edge-aware graph attention~\cite{Gong_2019_CVPR}. This formulation enables nonlinear, feature-dependent attention scoring, which guides the aggregation of flow information into endpoint representations. The attention scoring function is defined as follows:}
\begin{equation}
    e_{ij} = \text{LeakyReLU}\Big(
    \text{KAN}\big(
        \revision{W_1} h_i \,\|\, \revision{W_2} h_j \,\|\, W_e e_{ij}^{\text{edge}}
    \big)
    \Big)
\label{eq:attention1}
\end{equation}

where \( e_{ij}^{\text{edge}} \) denotes the feature vector of the flow connecting nodes \( i \) and \( j \), while \( h_i \) and \( h_j \) represent the corresponding node features. The operator \( || \) denotes concatenation and \revision{${W_1}$}, \revision{${W_2}$}, and ${W_e}$ denote learnable weight matrices of nodes and edges, respectively. \revision{The resulting attention scores are normalized over each source node's outgoing edges to determine the relative contribution of individual flows when constructing endpoint representations.}
\begin{figure}[t]
    \centering
    \includegraphics[width=1.00\linewidth]{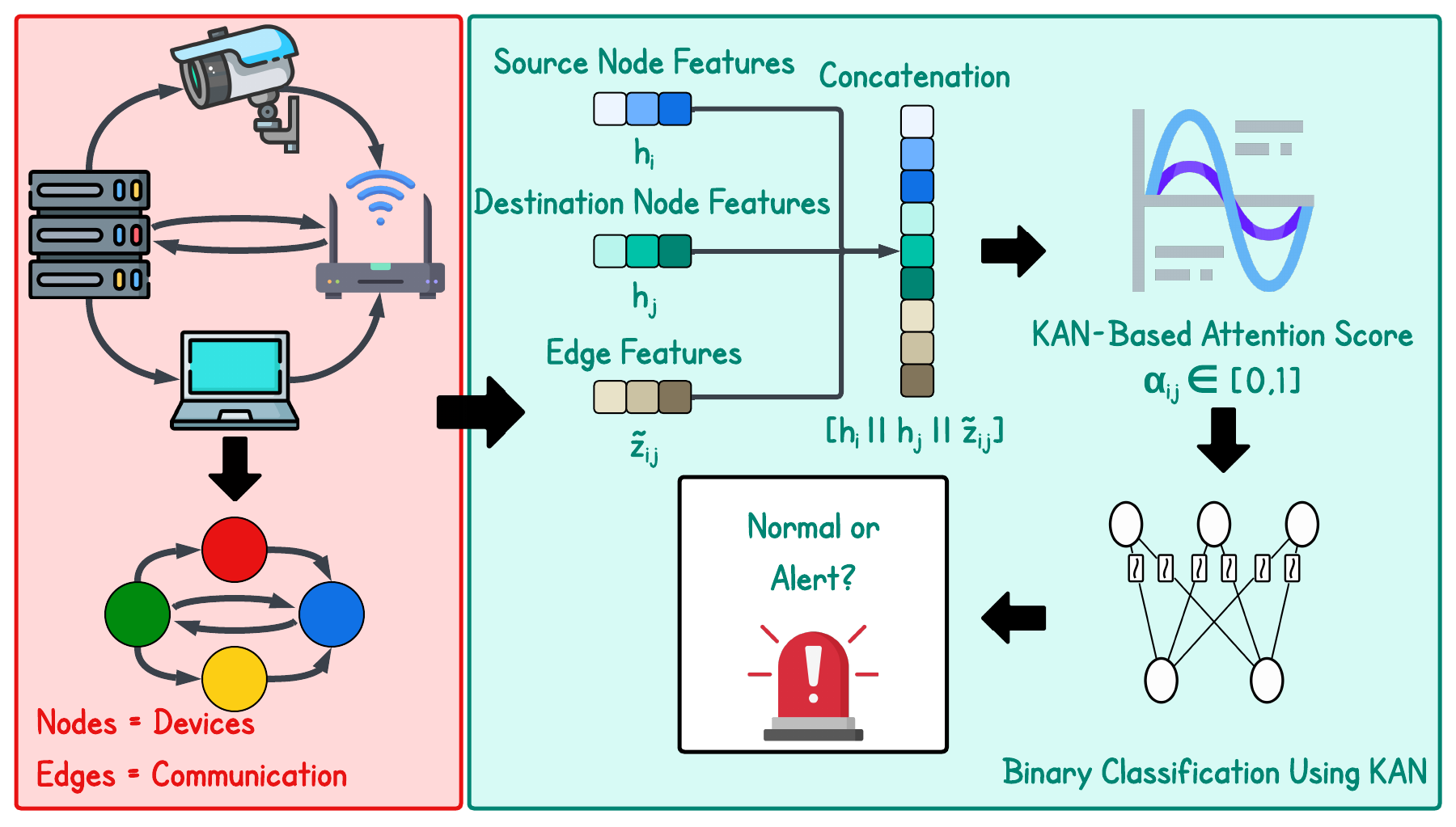}
    \caption{High-level architecture of EGAT-KAN for IoT intrusion detection. \revision{Network flows are represented as attributed edges in a directed multi-edge graph. KAN-based attention guides the aggregation of flow information into endpoint representations, which are combined with individual edge attributes for KAN-based flow classification.}}
    \label{fig:overview}
\end{figure}

In our proposed framework, we utilized the KAN to calculate attention scores using concatenated node and edge features via non-linear transformations. Additionally, KAN serves as the final layer for binary classification. KAN is inspired by the Kolmogorov-Arnold representation theorem, which states that any continuous multivariate function can be represented as a finite superposition (sum) of continuous univariate functions~\cite{liu2024kan}. Mathematically, it is represented as:

\begin{equation}
    f(x) = f(x_1, \dots, x_n) = \sum_{q=1}^{2n+1} \Phi_q \left( \sum_{p=1}^n \varphi_{q,p}(x_p) \right)
    \label{eq:kan}
\end{equation}

where each \( \varphi_{q,p} \) is a mapping from \( [0, 1] \) to \( \mathbb{R} \), and each \( \Phi_q \) is a real-valued function.

Liu et al.~\cite{liu2024kan} presented a neural network that incorporates Eq.~\eqref{eq:kan}. The design of this network ensures that all learnable functions are univariate and parameterized as B-splines. Specifically, the KAN is given by $\mathbf{x}^{(l+1)} = \Phi^{(l)} \mathbf{x}^{(l)}$, where $\Phi^{(l)} =
[\phi_{i,j}^{(l)}]_{i=1,\ldots,m;\,j=1,\ldots,n}
\in \mathbb{R}^{m\times n}$ denotes a matrix
of learnable univariate functions.

\begin{algorithm}[t]
\caption{EGAT-KAN}
\label{alg:multi_edge_gnn}
\KwIn{Graph $G=(V,E)$, node features $X$, edge features $E_{\text{attr}}$}
\KwOut{\revision{Edge classification logits $Z_{ij}$}}

\textbf{Initialization:} \\
$h^{0}_v \leftarrow X_v$ for all $v \in V$ \\
$\tilde{z}^{0}_{ij} \leftarrow E_{\text{attr},ij}$ for all $(i,j) \in E$

\BlankLine
\textbf{KAN-Based Attention Mechanism}

\ForEach{edge $(i,j) \in E$}{
    Project node and edge features:\\
    \qquad $h_i = W_1 h^{0}_i$ \\
    \qquad $h_j = W_2 h^{0}_j$ \\
    \qquad $\tilde{z}_{ij} = W_e \tilde{z}^{0}_{ij}$

    Form concatenated input: \\
    \qquad $u_{ij} = [h_i \,\Vert\, h_j \,\Vert\, \tilde{z}_{ij}]$

    Compute raw KAN attention score: \\
    \qquad $e_{ij} = \text{LeakyReLU}(\text{KAN}(u_{ij}))$

    Normalize across neighbors with respect to source node $i$: \\
    \qquad $\alpha_{ij} = \text{Softmax}_{j}(e_{ij})$

    Compute weighted message: \\
    \qquad $m_{ij} = \alpha_{ij} \cdot \tilde{z}_{ij}$
}
Aggregate edge messages to update node features: \\
\qquad $h^{1}_i = \sum_{j:(i,j)\in E} m_{ij}$

Apply nonlinearity and dropout: \\
\qquad $h^{1}_i = \text{Dropout}(\text{ReLU}(W_{\text{out}} h^{1}_i))$

\BlankLine
\textbf{KAN Edge Classification}

\ForEach{edge $(i,j) \in E$}{
    Project original edge attributes:\\
    \qquad $\hat{z}_{ij} = W_{\text{edge}} \tilde{z}^{0}_{ij}$

    Form final KAN input: \\
    \qquad $s_{ij} = [h^{1}_i \,\Vert\, h^{1}_j \,\Vert\, \hat{z}_{ij}]$

    \revision{Compute edge classification logit via KAN:} \\
    \qquad $Z_{ij} = \text{KAN}(s_{ij})$
}

\Return{$Z_{ij}$ for all edges $(i,j)\in E$}
\end{algorithm}

Fig.~\ref{fig:overview} illustrates the EGAT-KAN architecture, and Algorithm~\ref{alg:multi_edge_gnn} summarizes its procedure. EGAT-KAN consists of two main modules. The first module computes KAN-based attention scores for each flow by projecting and concatenating the source-node, destination-node, and edge-feature representations. The resulting scores are normalized and used to weight the projected edge features, which are aggregated to update endpoint representations. This allows flow attributes to directly guide message passing and capture nonlinear source-destination-flow interactions.

The second module performs edge classification. For each edge, EGAT-KAN concatenates the updated representations of the source and destination nodes with the projected original edge attributes. This representation is passed through a final KAN layer to produce an edge-level logit, which is converted into a malicious-flow probability using a sigmoid function. Thus, the final decision for each communication is based on both its own flow attributes and the relational context learned from the surrounding communication graph.

\section{Experimental Setup}

\subsection{Datasets}

\begin{table}[t]
\centering
  \caption{Dataset Details}
  \label{tab:dataset-details}
  \resizebox{\columnwidth}{!}{%
  \begin{tabular}{cccc}
    \toprule
    Datasets & Total Data & Normal Data & Attack Data\\
    \midrule
        BoT-IoT~\cite{koroniotis2019towards} & 3,668,522 & 477 & 3,668,045\\
        NF-BoT-IoT~\cite{sarhan2021netflow} & 600,100 & 13,859 & 586,241\\
        ToN-IoT~\cite{moustafa2021new} & 461,043 & 300,000 & 161,043\\
        NF-ToN-IoT~\cite{sarhan2021netflow} & 1,379,274 & 270,279 & 1,108,995\\
        \revision{IoTID20~\cite{10.1007/978-3-030-47358-7_52}}& \revision{625,783} & \revision{40,073} & \revision{585,710}\\
        UNSW-NB15~\cite{7348942} & \revision{2,540,044} & \revision{2,218,761} & 321,283\\
        NF-UNSW-NB15~\cite{sarhan2021netflow} & 1,623,118 & 1,550,712 & 72,406 \\
        NF-CSE-CIC-IDS2018~\cite{sarhan2021netflow} & \revision{8,392,401} & \revision{7,373,198} & \revision{1,019,203} \\
        NF-UNSW-NB15-v2~\cite{sarhan2022towards} & 2,390,275 & 2,295,222 & 95,053 \\
    \bottomrule
  \end{tabular}%
  }
\end{table}

We evaluate EGAT-KAN using nine public intrusion detection datasets covering IoT, enterprise, and NetFlow-style network traffic. The selected benchmarks include both packet-derived flow datasets and lightweight NetFlow representations, enabling evaluation under heterogeneous traffic characteristics and feature spaces. Table~\ref{tab:dataset-details} summarizes the dataset statistics used in our experiments.

\subsection{Data Preprocessing}

Columns with more than 90\% missing values were removed from each dataset. \revision{The remaining categorical attributes were transformed using target encoding, with the encoder fitted exclusively on the training set and subsequently applied to the validation and test sets to prevent information leakage across data partitions.} Numerical attributes were standardized using \textit{StandardScaler}, also fit on the training split and applied to the remaining splits. IP addresses were used only to construct the communication graph and were not included as input features. Other non-predictive attributes, including ports, IDs, timestamps, and attack-category labels, were removed before training.

After preprocessing, the number of edge features was 11 for BoT-IoT, 8 for NF-BoT-IoT, 16 for ToN-IoT, 8 for NF-ToN-IoT, 77 for IoTID20, 40 for UNSW-NB15, 8 for NF-UNSW-NB15, 8 for NF-CSE-CIC-IDS2018, and 39 for NF-UNSW-NB15-v2. Node features were initialized as all-one vectors, $\mathbf{x}_v = \{1, \dots, 1\}$, with dimensionality equal to the corresponding edge-feature dimension.

\begin{table*}[ht]
\centering
\caption{Graph Statistics for Training, Validation, and Testing Sets: Node and Edge Counts}

\label{tab:combined_graph_stats}
\setlength{\tabcolsep}{6pt}  
\begin{tabular}{l
                >{\centering\arraybackslash}p{1.2cm}
                >{\centering\arraybackslash}p{1.8cm}|
                >{\centering\arraybackslash}p{1.2cm}
                >{\centering\arraybackslash}p{1.8cm}|
                >{\centering\arraybackslash}p{1.2cm}
                >{\centering\arraybackslash}p{1.8cm}}
\toprule
\multirow{2}{*}{\textbf{Dataset}} & 
\multicolumn{2}{c|}{\textbf{Training}} & 
\multicolumn{2}{c|}{\textbf{Validation}} & 
\multicolumn{2}{c}{\textbf{Testing}} \\
\cmidrule(lr){2-3} \cmidrule(lr){4-5} \cmidrule(lr){6-7}
& \textbf{Nodes} & \textbf{Edges} & 
  \textbf{Nodes} & \textbf{Edges} & 
  \textbf{Nodes} & \textbf{Edges} \\
\midrule

BoT-IoT & 85 & 2,567,965 & 49 & 550,278 & 43 & 550,279 \\

NF-BoT-IoT & 120 & 420,070 & 66 & 90,015 & 65 & 90,015 \\

ToN-IoT & 12,909 & 322,730 & 4,432 & 69,156 & 4,416 & 69,157 \\

NF-ToN-IoT & 1,378 & 965,491 & 765 & 206,891 & 762 & 206,892 \\

\revision{IoTID20} & \revision{40,769} & \revision{438,048} & \revision{9,259} & \revision{93,867} & \revision{9,097} & \revision{93,868} \\

UNSW-NB15 & 49 & 1,778,030 & 48 & 381,007 & 48 & 381,007 \\

NF-UNSW-NB15 & 44 & 1,136,182 & 43 & 243,468 & 43 & 243,468 \\

NF-CSE-CIC-IDS2018 & 79,403 & 5,874,680 & 40,180 & 1,258,860 & 40,156 & 1,258,861 \\

NF-UNSW-NB15-v2 & 44 & 1,673,192 & 41 & 358,541 & 41 & 358,542 \\

\bottomrule
\end{tabular}
\end{table*}

\subsection{Graph Construction}

\revision{Network traffic is represented as a directed multi-edge graph $G=(V,E)$, following the edge-centric representation of~\cite{lo2022graphsage}. Each unique IP address appearing as a source or destination is represented as a node $v\in V$, while each network-flow record is represented as a directed edge $e_{ij}\in E$ connecting its source node $v_i$ to its destination node $v_j$. The IP addresses are mapped to integer node identifiers, and the edge direction follows the original source-to-destination communication.}

\revision{Unlike a simple graph, the multi-edge representation preserves repeated communications between the same pair of endpoints. Each network-flow record is represented as an individual edge with its corresponding feature vector, even when multiple records share identical source and destination addresses. Such parallel edges are retained without merging or aggregation during graph construction, preserving the distinct traffic characteristics and classification labels of individual communication instances. This representation enables the model to capture multiple interactions between the same endpoints while maintaining flow-level information for edge classification.}

\revision{Each dataset is partitioned into training, validation, and testing subsets using stratified random sampling based on the binary benign/attack labels, with proportions of 70\%, 15\%, and 15\%, respectively (see Table~\ref{tab:combined_graph_stats}). A separate graph is constructed independently for each subset, with nodes and edges derived exclusively from the corresponding partition. Node identifiers are assigned independently within each graph, and no edges or neighborhood information are shared across the training, validation, and testing graphs. This ensures strict graph-level separation between the data partitions, preventing information leakage through cross-partition message passing or neighborhood aggregation.}

\begin{figure}[h]
    \centering
    \includegraphics[width=0.50\linewidth]{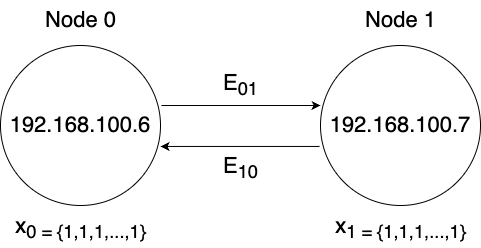}
    \caption{\revision{Illustration of the directed multi-edge graph construction. Nodes represent network endpoints initialized with all-one feature vectors, while directed edges represent individual network flows with associated traffic attributes. Multiple edges may connect the same source and destination nodes.}}
    \label{fig:graph}
\end{figure}

\revision{As illustrated in Fig.~\ref{fig:graph}, two endpoints may be connected by multiple directed edges, each carrying its own feature representation. For a graph with $N$ nodes and $M$ flow records, the node-feature matrix is defined as $\mathbf{X}\in\mathbb{R}^{N\times d}$, where $d$ denotes the edge-feature dimensionality. Following~\cite{lo2022graphsage}, each node is initialized with an all-one feature vector $\mathbf{x}_v=\mathbf{1}_d$. The edge-feature matrix $\mathbf{E}_{attr}\in\mathbb{R}^{M\times d}$ contains the preprocessed traffic attributes, while the edge-index matrix $\mathbf{E}_{index}\in\mathbb{N}^{2\times M}$ stores the directed source-destination node pairs. The corresponding binary edge labels are maintained separately for supervised edge classification.}

\subsection{Training Configuration}

\revision{All experiments were conducted in Python 3.11.7 using PyTorch 2.5.1 with CUDA 12.4. To ensure a fair and consistent comparison, all evaluated methods were trained and assessed using identical training, validation, and test partitions (70\%/15\%/15\%, respectively). The same preprocessing procedures and evaluation protocols were maintained across all methods. The GNN models were trained using the Adam optimizer with a learning rate of $0.01$, weight decay of $1\times10^{-4}$, and edge mini-batches of size 200,000. The hidden dimension was set to 32, with a dropout rate of 0.2.}

\revision{The KAN-based attention and edge-classification modules each comprised a single KAN layer with widths $[96,1]$, configured with grid size $g=8$ and spline order $k=2$ using the \texttt{pykan} library\footnote{\url{https://github.com/KindXiaoming/pykan}}. The spline grids were initialized over $[-1,1]$ and remained fixed throughout training. During mini-batch training, attention normalization and neighborhood aggregation were performed over the edges within each mini-batch, while validation and testing used their respective complete graphs.}

\revision{Training was conducted for a maximum of 500 epochs, with early stopping applied after 20 consecutive epochs without improvement in validation macro-F1. To account for randomness, experiments were repeated using five independent random seeds $\{1,2,3,4,5\}$. Binary cross-entropy with logits was employed as the training objective. At each validation epoch, the classification threshold was optimized to maximize validation macro-F1. The model checkpoint and corresponding threshold achieving the highest validation macro-F1 were retained for final testing, with the threshold held fixed during test evaluation.}

\section{Results and Discussion}

In this section, we present the results of our network attack detection using the EGAT-KAN method.

\subsection{Performance Metrics}

To evaluate network attack detection performance, we report accuracy, macro-averaged precision, macro-averaged recall, macro-averaged F1-score, false negative rate (FNR), false positive rate (FPR), \revision{area under the receiver operating characteristic curve (AUROC), and area under the precision-recall curve (AUPRC).} Macro-averaged precision, recall, and F1-score account for class imbalance by giving equal importance to benign and attack classes. For classes with no predicted samples, undefined precision values are assigned zero when computing macro-averaged metrics. FNR measures missed attacks, and FPR measures false alarms. \revision{AUROC evaluates the model's ability to distinguish between benign and malicious traffic across different classification thresholds, while AUPRC summarizes the precision-recall trade-off across thresholds and is particularly informative for evaluating attack detection performance in imbalanced datasets.}

\subsection{Network Attack Detection Performance}

\begin{table*}[ht]
\centering
\caption{Performance comparison of E-GraphSAGE, NE-GConv, EMA-IDS, and EGAT-KAN across datasets. Precision, recall, and F1-score are macro-averaged, whereas accuracy, FNR, FPR, \revision{AUROC and AUPRC} are computed using standard definitions. Reported results correspond to the mean $\pm$ standard deviation across five runs with distinct seeds, and the best values are emphasized in \textbf{bold}.}

\label{tab:results}
\resizebox{\textwidth}{!}{%
\begin{tabular}{l|l|cccccccc}
\toprule
\textbf{Model} & \textbf{Dataset} & \textbf{Acc} & \textbf{Prec} & \textbf{Rec} & \textbf{F1} & \textbf{FNR} & \textbf{FPR} & \textbf{\revision{AUROC}} & \revision{\textbf{AUPRC}} \\
\midrule

\multirow{9}{*}{\textbf{E-GraphSAGE~\cite{lo2022graphsage}}}
& BoT-IoT & \textbf{1.00 $\pm$0.00} & \revision{0.91 $\pm$0.16} & \revision{0.81 $\pm$0.12} & \revision{0.81 $\pm$0.12} & \textbf{0.00 $\pm$0.00} & \revision{0.39 $\pm$0.24} & \revision{0.88 $\pm$0.14} & \revision{\textbf{1.00 $\pm$0.00}}\\
& NF-BoT-IoT & \revision{\textbf{0.99 $\pm$0.00}} & \revision{0.93 $\pm$0.01} & \revision{0.76 $\pm$0.00} & \revision{\textbf{0.82 $\pm$0.00}} & \revision{\textbf{0.00 $\pm$0.00}} & \revision{0.48 $\pm$0.01} & \revision{0.88 $\pm$0.00} & \revision{0.99 $\pm$0.01}\\
& ToN-IoT & \revision{0.85 $\pm$0.01} & \revision{0.87 $\pm$0.02} & \revision{0.80 $\pm$0.01} & \revision{0.82 $\pm$0.01} & \revision{0.37 $\pm$0.03} & \revision{0.04 $\pm$0.02} & \revision{0.95 $\pm$0.02} & \revision{0.90 $\pm$0.03} \\
& NF-ToN-IoT & \revision{\textbf{1.00 $\pm$0.00}} & \revision{0.99 $\pm$0.01} & \revision{\textbf{1.00 $\pm$0.00}} & \revision{\textbf{1.00 $\pm$0.00}} & \revision{\textbf{0.00 $\pm$0.00}} & \revision{\textbf{0.00 $\pm$0.00}} & \revision{\textbf{1.00 $\pm$0.00}} & \revision{\textbf{1.00 $\pm$0.00}}\\
& \revision{IoTID20} & \revision{0.86 $\pm$0.06} & \revision{0.73 $\pm$0.15} & \revision{0.71 $\pm$0.14} & \revision{0.60 $\pm$0.04} & \revision{0.11 $\pm$0.09} & \revision{0.47 $\pm$0.37} & \revision{0.87 $\pm$0.02} & \revision{0.99 $\pm$0.00}\\
& UNSW-NB15 & \revision{0.98 $\pm$0.01} & \revision{0.94 $\pm$0.01} & \revision{0.97 $\pm$0.03} & \revision{0.96 $\pm$0.02} & \revision{0.04 $\pm$0.05} & \revision{0.02 $\pm$0.00} & \revision{0.99 $\pm$0.00} & \revision{0.87 $\pm$0.04} \\
& NF-UNSW-NB15 & 0.97 $\pm$0.00 & \revision{0.82 $\pm$0.00} & \revision{0.93 $\pm$0.08} & \revision{0.86 $\pm$0.04} & \revision{0.12 $\pm$0.16} & \revision{0.02 $\pm$0.00} & \revision{0.99 $\pm$0.00} & \revision{0.69 $\pm$0.00} \\
& NF-CSE-CIC-IDS2018 & \revision{\textbf{0.99 $\pm$0.00}} & \revision{\textbf{0.99 $\pm$0.00}} & \revision{0.97 $\pm$0.00} & \revision{\textbf{0.98 $\pm$0.00}} & \revision{\textbf{0.05 $\pm$0.00}} & \revision{\textbf{0.00 $\pm$0.00}} & \revision{\textbf{1.00 $\pm$0.00}} & \revision{0.96 $\pm$0.02} \\
& NF-UNSW-NB15-v2 & \revision{0.99 $\pm$0.00} & \revision{0.92 $\pm$0.00} & \revision{0.97 $\pm$0.02} & \revision{0.94 $\pm$0.01} & \revision{0.05 $\pm$0.04} & \revision{0.01 $\pm$0.00} & \revision{\textbf{1.00 $\pm$0.00}} & \revision{0.87 $\pm$0.01} \\

\midrule

\multirow{9}{*}{\textbf{NE-GConv~\cite{altaf2023ne}}}
& BoT-IoT & \textbf{1.00 $\pm$0.00} & \revision{0.65 $\pm$0.17} & \revision{0.94 $\pm$0.09} & \revision{0.69 $\pm$0.15} & \textbf{0.00 $\pm$ 0.00} & \revision{0.11 $\pm$0.19} & \revision{\textbf{0.99 $\pm$0.00}} & \revision{0.99 $\pm$0.03} \\
& NF-BoT-IoT & \revision{\textbf{0.99 $\pm$0.00}} & \revision{\textbf{0.98 $\pm$0.03}} & \revision{0.73 $\pm$0.01} & \revision{0.81 $\pm$0.00} & \revision{\textbf{0.00 $\pm$0.00}} & \revision{0.53 $\pm$0.02} & \revision{0.86 $\pm$0.02} & \revision{0.97 $\pm$0.00} \\
& ToN-IoT & \revision{0.87 $\pm$0.05} & \revision{0.88 $\pm$0.05} & \revision{0.84 $\pm$0.07} & \revision{0.85 $\pm$0.06} & \revision{0.27 $\pm$0.14} & \revision{0.06 $\pm$0.04} & \revision{0.91 $\pm$0.08} & \revision{0.86 $\pm$0.11} \\
& NF-ToN-IoT & \revision{0.99 $\pm$0.00} & \revision{0.99 $\pm$0.01} & \revision{0.99 $\pm$0.01} & \revision{0.99 $\pm$0.01} & \revision{0.01 $\pm$0.01} & \revision{0.02 $\pm$0.01} & \revision{\textbf{1.00 $\pm$0.00}} & \revision{\textbf{1.00 $\pm$0.00}} \\
& \revision{IoTID20} & \revision{0.81 $\pm$0.00} & \revision{0.61 $\pm$0.00} & \revision{0.82 $\pm$0.00} & \revision{0.62 $\pm$0.00} & \revision{0.19 $\pm$0.00} & \revision{\textbf{0.17 $\pm$0.00}} & \revision{0.87 $\pm$0.00} & \revision{0.99 $\pm$0.00}\\
& UNSW-NB15 & \revision{0.98 $\pm$0.00} & \revision{0.94 $\pm$0.00} & \revision{\textbf{0.98 $\pm$0.01}} & \revision{0.96 $\pm$0.01} & \revision{\textbf{0.01 $\pm$0.02}} & \revision{0.02 $\pm$0.00} & \revision{0.99 $\pm$0.00} & \revision{0.85 $\pm$0.04} \\
& NF-UNSW-NB15 & \revision{0.98 $\pm$0.00} & \revision{0.82 $\pm$0.00} & \revision{\textbf{0.98 $\pm$0.01}} & \revision{0.89 $\pm$0.00} & \revision{\textbf{0.01 $\pm$0.02}} & \revision{0.03 $\pm$0.00} & \revision{0.99 $\pm$0.00} & \revision{0.70 $\pm$0.02} \\
& NF-CSE-CIC-IDS2018 & \textbf{0.99 $\pm$0.00}& \revision{\textbf{0.99 $\pm$0.01}} & \revision{\textbf{0.98 $\pm$0.00}} & \revision{\textbf{0.98 $\pm$0.00}} & \revision{\textbf{0.05 $\pm$0.01}} & \textbf{0.00 $\pm$0.00} & \revision{\textbf{1.00 $\pm$0.00}} & \revision{0.96 $\pm$0.04} \\
& NF-UNSW-NB15-v2 & 0.99 $\pm$0.00 & 0.92 $\pm$0.00 & \textbf{1.00 $\pm$0.00} & 0.95 $\pm$0.00 & \textbf{0.00 $\pm$0.00} & 0.01 $\pm$0.00 & \revision{\textbf{1.00 $\pm$0.00}} & \revision{0.85 $\pm$0.01} \\

\midrule

\multirow{9}{*}{\textbf{EMA-IDS~\cite{deng2025edge}}}
& BoT-IoT & \textbf{1.00 $\pm$0.00} & \revision{\textbf{1.00 $\pm$0.00}} & \revision{\textbf{0.96 $\pm$0.06}} & \revision{\textbf{0.98 $\pm$0.03}} & \textbf{0.00 $\pm$ 0.00} & \revision{\textbf{0.07 $\pm$0.12}} & \revision{0.96 $\pm$0.06} & \revision{0.90 $\pm$0.20}  \\
& NF-BoT-IoT & \textbf{0.99 $\pm$0.00} & \revision{0.97 $\pm$0.04} & \revision{0.72 $\pm$0.01} & \revision{0.80 $\pm$0.01} & \textbf{0.00 $\pm$0.00} & \revision{0.56 $\pm$0.01} & \revision{0.72 $\pm$0.08} & \revision{0.94 $\pm$0.03} \\
& ToN-IoT & \revision{0.84 $\pm$0.05} & \revision{0.83 $\pm$0.05} & \revision{0.81 $\pm$0.06} & \revision{0.82 $\pm$0.06} & \revision{0.28 $\pm$0.10} & \revision{0.10 $\pm$0.02} & \revision{0.93 $\pm$0.05} & \revision{0.87 $\pm$0.06} \\
& NF-ToN-IoT & \revision{0.88 $\pm$0.07} & \revision{0.83 $\pm$0.09} & \revision{0.87 $\pm$0.04} & \revision{0.84 $\pm$0.08} & \revision{0.11 $\pm$0.08} & \revision{0.16 $\pm$0.04} & \revision{0.89 $\pm$0.06} & \revision{0.95 $\pm$0.02} \\
& \revision{IoTID20} & \revision{0.78 $\pm$0.12} & \revision{0.64 $\pm$0.15} & \revision{0.65 $\pm$0.11} & \revision{0.52 $\pm$0.00} & \revision{0.20 $\pm$0.16} & \revision{0.49 $\pm$0.38} & \revision{0.74 $\pm$0.02} & \revision{0.98 $\pm$0.00}\\
& UNSW-NB15 & 0.98 $\pm$0.00 & 0.94 $\pm$0.00 & \revision{\textbf{0.98 $\pm$0.02}} & 0.96 $\pm$\revision{0.01} & \revision{0.03 $\pm$0.03} & 0.02 $\pm$0.00 & \revision{0.99 $\pm$0.00} & \revision{0.93 $\pm$0.02} \\
& NF-UNSW-NB15 & \revision{0.97 $\pm$0.00} & 0.82 $\pm$\revision{0.01} & \revision{0.89 $\pm$0.09} & \revision{0.85 $\pm$0.04} & \revision{0.20 $\pm$0.18} & \revision{0.02 $\pm$0.00} & \revision{0.97 $\pm$0.03} & \revision{0.68 $\pm$0.07} \\
& NF-CSE-CIC-IDS2018 & \revision{0.89 $\pm$0.02} & \revision{0.82 $\pm$0.19} & \revision{0.54 $\pm$0.08} & \revision{0.53 $\pm$0.12} & \revision{0.92 $\pm$0.16} & \textbf{0.00 $\pm$0.00} & \revision{0.98 $\pm$0.00} & \revision{0.94 $\pm$0.04} \\
& NF-UNSW-NB15-v2 & \revision{0.98 $\pm$0.01} & \revision{0.92 $\pm$0.00} & \revision{0.83 $\pm$0.10} & \revision{0.86 $\pm$0.06} & \revision{0.34 $\pm$0.19} & \revision{\textbf{0.00 $\pm$0.00}} & \revision{\textbf{1.00 $\pm$0.00}} & \revision{0.84 $\pm$0.04} \\

\midrule
\multirow{9}{*}{\textbf{EGAT-KAN (Ours)}}
& BoT-IoT & \textbf{1.00 $\pm$0.00} & \revision{0.93 $\pm$0.06} & \revision{0.70 $\pm$0.16} & \revision{0.74 $\pm$0.15} & \textbf{0.00 $\pm$0.00} & \revision{0.60 $\pm$0.32} & \revision{0.72 $\pm$0.18} & \revision{\textbf{1.00 $\pm$0.00}} \\
& NF-BoT-IoT & \revision{0.98 $\pm$0.02} & \revision{0.87 $\pm$0.12} & \revision{\textbf{0.80 $\pm$0.06}} & \revision{0.80 $\pm$0.05} & \revision{0.01 $\pm$0.02} & \revision{\textbf{0.39 $\pm$0.15}} & \revision{\textbf{0.98 $\pm$0.00}} & \revision{\textbf{1.00 $\pm$0.00}}\\
& ToN-IoT & \revision{\textbf{1.00 $\pm$0.00}} & \revision{\textbf{1.00 $\pm$0.00}} & \revision{\textbf{1.00 $\pm$0.00}} & \revision{\textbf{1.00 $\pm$0.00}} & \revision{\textbf{0.01 $\pm$0.01}}& \textbf{0.00 $\pm$0.00} & \revision{\textbf{1.00 $\pm$0.00}} & \revision{\textbf{1.00 $\pm$0.00}} \\
& NF-ToN-IoT & \textbf{1.00 $\pm$0.00} & \textbf{1.00 $\pm$0.00} & \textbf{1.00 $\pm$0.00} & \textbf{1.00 $\pm$0.00} & \textbf{0.00 $\pm$0.00} & \textbf{0.00 $\pm$0.00} & \textbf{1.00 $\pm$0.00} & \textbf{1.00 $\pm$0.00} \\
& \revision{IoTID20} & \revision{\textbf{0.99 $\pm$0.00}} & \revision{\textbf{0.99 $\pm$0.00}} & \revision{\textbf{0.91 $\pm$0.00}} & \revision{\textbf{0.95 $\pm$0.00}} & \revision{\textbf{0.00 $\pm$0.00}} & \revision{\textbf{0.17 $\pm$0.00}} & \revision{\textbf{0.99 $\pm$0.00}} & \revision{\textbf{1.00 $\pm$0.00}} \\
& UNSW-NB15 & \textbf{0.99 $\pm$0.00} & \textbf{0.98 $\pm$0.00} & \textbf{0.98 $\pm$0.00} & \textbf{0.98 $\pm$0.00} & 0.03 $\pm$0.00 & \revision{\textbf{0.00 $\pm$0.00}} & \revision{\textbf{1.00 $\pm$0.00}} & \revision{\textbf{1.00 $\pm$0.00}} \\
& NF-UNSW-NB15 & \textbf{0.99 $\pm$0.00} & \textbf{0.91 $\pm$0.00} & 0.93 $\pm$0.01 & \textbf{0.92 $\pm$0.00} & 0.12 $\pm$0.01 & \textbf{0.01 $\pm$0.00} & \textbf{1.00 $\pm$0.00} & \textbf{0.92 $\pm$0.00} \\
& NF-CSE-CIC-IDS2018 & \textbf{0.99 $\pm$0.00} & \revision{\textbf{0.99 $\pm$0.00}} & \revision{0.97 $\pm$0.00} & \revision{\textbf{0.98 $\pm$0.00}} & \revision{0.07 $\pm$0.01} & \textbf{0.00 $\pm$0.00} & \revision{0.99 $\pm$0.00} & \revision{\textbf{0.97 $\pm$0.00}} \\
& NF-UNSW-NB15-v2 & \textbf{1.00 $\pm$0.00} & \revision{\textbf{0.96 $\pm$0.00}} & 0.99 $\pm$0.00 & \textbf{0.98 $\pm$0.00} & 0.02 $\pm$0.00 & \textbf{0.00 $\pm$0.00} & \revision{\textbf{1.00 $\pm$0.00}} & \revision{\textbf{0.99 $\pm$0.00}} \\

\bottomrule
\end{tabular}%
}
\end{table*}

\revision{We compare EGAT-KAN with three supervised graph-based baselines: E-GraphSAGE~\cite{lo2022graphsage}, NE-GConv~\cite{altaf2023ne}, and EMA-IDS~\cite{deng2025edge}. All methods are implemented within the same training pipeline and evaluated using identical training, validation, and test partitions. Results are reported as mean $\pm$ standard deviation across five runs with distinct random seeds.}

\revision{As shown in Table~\ref{tab:results}, EGAT-KAN achieves the highest or joint-highest macro-F1 on seven of the nine datasets. The most substantial improvement is observed on IoTID20, where macro-F1 increases from 0.62 to 0.95. On ToN-IoT, macro-F1 increases from 0.85 to 1.00, with AUROC and AUPRC both reaching 1.00, while on the UNSW-NB15 family, macro-F1 improvements range from 0.02 to 0.03. Notably, on NF-UNSW-NB15, EGAT-KAN achieves an AUPRC of $0.92$, compared with $0.70$ for the strongest baseline, indicating improved precision-recall discrimination.}

\revision{However, the BoT-IoT family exposes limitations under severe class imbalance. On BoT-IoT, where benign flows constitute a negligible fraction of the dataset, EGAT-KAN achieves a macro-F1 of $0.74$ and an FPR of $0.60$, compared with $0.98$ and $0.07$, respectively, for EMA-IDS. Its AUROC of $0.72$ also indicates weaker discrimination, despite near-perfect accuracy and AUPRC, which are influenced by the overwhelming prevalence of attack traffic. On NF-BoT-IoT, EGAT-KAN reduces FPR to $0.39$ from the lowest baseline value of $0.48$, but the false-alarm rate remains substantial. These findings suggest that limited benign-class representation may contribute to unreliable false-positive control.}

\revision{Notably, improvements in aggregate metrics do not always reduce class-specific errors. On IoTID20, EGAT-KAN substantially improves macro-F1 while matching the lowest baseline FPR of $0.17$. Similarly, EGAT-KAN records an FNR of $0.07$ on NF-CSE-CIC-IDS2018, compared with $0.05$ for the strongest baselines, despite matching their macro-F1 of $0.98$. These trade-offs highlight the importance of evaluating both threshold-independent discrimination and operating-point-specific errors. This is partly attributable to threshold selection based on validation macro-F1 without explicitly constraining FPR or FNR.}

\begin{figure}[t]
    \centering
    \includegraphics[width=0.60\linewidth]{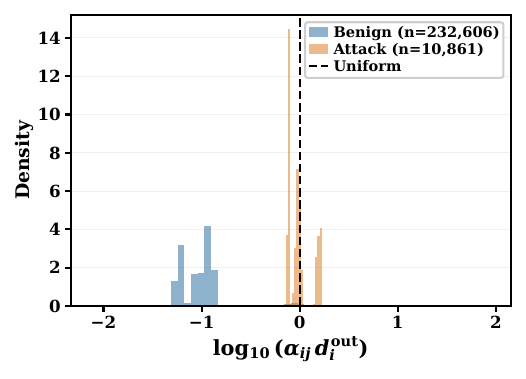}
    \caption{\revision{Distribution of degree-adjusted KAN attention weights $\log_{10}(\alpha_{ij}d_i^{\mathrm{out}})$ for benign and malicious flows on NF-UNSW-NB15, where $\alpha_{ij}$ is the normalized attention weight and $d_i^{\mathrm{out}}$ is the source-node out-degree ($>1$). The dashed line denotes uniform attention.}}
    \label{fig:unsw_tsne}
\end{figure}

\revision{
Fig.~\ref{fig:unsw_tsne} illustrates the distribution of learned attention weights on the NF-UNSW-NB15 test graph. To account for differences in source-node out-degree, attention weights are expressed relative to uniform weighting as $\log_{10}(\alpha_{ij}d_i^{\mathrm{out}})$. The results show that malicious flows generally receive higher relative attention than benign flows, indicating that the KAN-based attention mechanism learns nonuniform, flow-dependent weighting during endpoint representation aggregation.
}
\begin{table}[t]
\centering
\caption{\revision{Ablation study on NF-UNSW-NB15 evaluating the contributions of KAN and MLP-based attention scoring and edge classification. Results are reported as mean $\pm$ standard deviation across five runs.}}
\label{tab:ablation_study}
\renewcommand{\arraystretch}{1.2}
\setlength{\tabcolsep}{9pt}
\begin{tabular}{lccc}
\toprule
\textbf{\revision{Architecture}} &
\textbf{\revision{Macro-F1}} &
\textbf{\revision{AUROC}} &
\textbf{\revision{AUPRC}} \\
\midrule

\revision{MLP--MLP} & \revision{0.89 $\pm$0.00} & \revision{0.99 $\pm$0.00} & \revision{0.84 $\pm$0.01} \\

\revision{MLP--KAN} & \revision{0.90 $\pm$0.01} & \revision{0.99 $\pm$0.00} & \revision{0.87 $\pm$0.03} \\

\revision{KAN--MLP} & \revision{0.90 $\pm$0.01} & \revision{0.99 $\pm$0.00} & \revision{0.87 $\pm$0.03} \\
\midrule

\textbf{\revision{KAN--KAN (Ours)}} &
\textbf{\revision{0.92 $\pm$0.00}} & \textbf{\revision{1.00 $\pm$0.00}} & \textbf{\revision{0.92 $\pm$0.00}} \\

\bottomrule
\end{tabular}
\end{table}

\revision{Overall, EGAT-KAN demonstrates competitive detection performance across diverse network traffic datasets, with particularly strong results on the ToN-IoT and UNSW-NB15 families. However, the elevated false-positive rates under severe class imbalance and higher false-negative rates on certain datasets highlight limitations in class-specific detection. These findings indicate that the effectiveness of EGAT-KAN depends on dataset characteristics and the selected classification operating point.}

\revision{\subsection{Ablation Study}}

\revision{To assess the individual contributions of KAN-based attention scoring and edge classification, we conduct an ablation study on the NF-UNSW-NB15 dataset using four architectural configurations: MLP--MLP, MLP--KAN, KAN--MLP, and KAN--KAN. The first component denotes the attention-scoring module, while the second represents the edge classifier. This comparison allows us to evaluate the effect of incorporating KAN into each module independently and in combination. The configurations are designed with comparable trainable parameter counts to control for differences in model capacity, enabling a more direct assessment of the contribution of KAN-based components.}

\revision{As shown in Table~\ref{tab:ablation_study}, the MLP--MLP configuration achieves a macro-F1 of $0.89$ and an AUPRC of $0.84$. Replacing either the attention module or the edge classifier with KAN improves macro-F1 to $0.90$ and AUPRC to $0.87$, indicating that both components contribute to detection performance. The complete KAN--KAN architecture achieves the highest macro-F1 of $0.92$, AUROC of $1.00$, and AUPRC of $0.92$, corresponding to absolute improvements of $0.03$ in macro-F1 and $0.08$ in AUPRC over MLP-MLP. These findings suggest that incorporating KAN in both attention scoring and edge classification provides complementary benefits, with the combined architecture achieving stronger detection performance than either individual modification.}

\revision{\subsection{Evaluation Under Time-Based Data Splitting}}

\begin{table*}[ht]
\centering
\caption{\revision{Detection performance under timestamp-based data splitting on ToN-IoT dataset (mean $\pm$ standard deviation over five runs).}}

\label{tab:results1}
\resizebox{\textwidth}{!}{%
\begin{tabular}{lcccccccc}
\toprule
\textbf{\revision{Model}} & \textbf{\revision{Acc}} & \textbf{\revision{Prec}} & \textbf{\revision{Rec}} & \textbf{\revision{F1}} & \textbf{\revision{FNR}} & \textbf{\revision{FPR}} & \textbf{\revision{AUROC}} & \textbf{\revision{AUPRC}} \\
\midrule

\textbf{\revision{E-GraphSAGE~\cite{lo2022graphsage}}}

& \revision{0.58 $\pm$0.11} & \revision{0.56 $\pm$0.20} & \revision{0.61 $\pm$0.10} & \revision{0.56 $\pm$0.15} & \revision{0.55 $\pm$0.23} & \revision{0.22 $\pm$0.18} & \revision{0.61 $\pm$0.08} & \revision{0.77 $\pm$0.03} \\

\textbf{\revision{NE-GConv~\cite{altaf2023ne}}}

& \revision{0.40 $\pm$0.00} & \revision{0.20 $\pm$0.00} & \revision{0.50 $\pm$0.00} & \revision{0.29 $\pm$0.00} & \revision{1.00 $\pm$0.00} & \revision{0.01 $\pm$0.01} & \revision{0.73 $\pm$0.16} & \revision{0.70 $\pm$0.07} \\

\textbf{\revision{EMA-IDS~\cite{deng2025edge}}}
& \revision{0.39 $\pm$0.00} & \revision{0.20 $\pm$0.00} & \revision{0.48 $\pm$0.00} & \revision{0.28 $\pm$0.00} & \revision{1.00 $\pm$0.00} & \revision{0.03 $\pm$0.00} & \revision{0.23 $\pm$0.17} & \revision{0.43 $\pm$0.06} \\

\midrule
\textbf{\revision{EGAT-KAN (Ours)}}

& \revision{0.70 $\pm$0.03} & \revision{0.76 $\pm$0.05} & \revision{0.73 $\pm$0.04} & \revision{0.69 $\pm$0.03} & \revision{0.47 $\pm$0.04} & \revision{0.06 $\pm$0.08} & \revision{0.85 $\pm$0.06} & \revision{0.81 $\pm$0.05} \\

\bottomrule
\end{tabular}%
}
\end{table*}

\revision{To further evaluate EGAT-KAN under temporal separation, network-flow records of the ToN-IoT dataset are first sorted by their timestamps and subsequently divided into training, validation, and testing partitions (70\%, 15\%, 15\%, respectively). This ensures that models are trained on earlier traffic and evaluated on later observations, providing a complementary assessment to random data splitting.}

\revision{As shown in Table~\ref{tab:results1}, EGAT-KAN achieves the highest macro-F1 of $0.69\pm0.03$, compared with $0.56\pm0.15$ for E-GraphSAGE. It also achieves the highest AUROC of $0.85$ and AUPRC of $0.81$, exceeding the strongest baseline values of $0.73$ and $0.77$, respectively. Nevertheless, its FNR of $0.47$ indicates that a substantial proportion of attacks remain undetected. These results suggest improved detection performance under timestamp-based partitioning, although this evaluation does not eliminate potential overlap in host identities across partitions.}

\section{Robustness and \revision{Structural} Analysis}

\revision{Beyond conventional detection performance, this section investigates the robustness of EGAT-KAN and the role of graph-based representations through three research questions:}

\begin{itemize}
    \item \revision{\textbf{RQ1:} \emph{How sensitive is EGAT-KAN to the obfuscation of selected malicious flow attributes?}}
    
    \item \revision{\textbf{RQ2:} \emph{Does incorporating communication context offer advantages over conventional flow-based classifiers under feature obfuscation?}}
    
    \item \revision{\textbf{RQ3:} \emph{To what extent does EGAT-KAN's detection performance depend on the underlying graph structure?}}
\end{itemize}

\revision{We address these questions through controlled feature-level obfuscation, comparative evaluation with tree-based classifiers, and graph topology perturbation experiments, respectively.}
\subsection{Robustness to Feature\revision{-Level} Obfuscation}

\revision{We simulate feature-level obfuscation by progressively modifying selected numerical attributes of malicious flows toward their corresponding benign reference means. The selected attributes represent traffic characteristics that an attacker may potentially influence, such as packet counts, byte volumes, and flow duration. Perturbations are applied in the original numerical feature space prior to standardization. Categorical attributes, where present, including their target-encoded representations, and all other unselected features remain unchanged.}

\revision{For a selected attribute $j$ of malicious flow $e$, the perturbation is defined as $\widetilde{x}_{e,j}
= x_{e,j}+\epsilon(\mu_{b,j}-x_{e,j})$, where $\mu_{b,j}$ denotes the mean of attribute $j$ among benign flows and $\epsilon\in[0,1]$ controls the perturbation strength. At $\epsilon=0$, the original attributes are preserved, whereas at $\epsilon=1$, only the selected malicious attributes are replaced by their corresponding benign means. Consequently, malicious flows do not necessarily become identical feature vectors, as their remaining attributes are preserved. Following perturbation, the numerical features are standardized using the training-fitted transformation. The original graph topology is retained, with only the selected edge attributes modified, while benign flows, node features, and edge labels remain unchanged.}

\revision{Although replacing selected attributes with benign means may introduce artificial regularities at higher perturbation strengths, the objective of this experiment is to systematically assess model sensitivity to feature-level obfuscation rather than reproduce realistic adversarial traffic. The perturbation therefore constitutes a controlled robustness evaluation rather than a constrained or adaptive evasion attack.}

\begin{table*}[ht]
\centering
\caption{\revision{Robustness of EGAT-KAN under feature-level perturbations.
Values represent macro-F1 (mean $\pm$ standard deviation)
across five random seeds. The parameter $\epsilon$ denotes
the perturbation strength toward the benign feature mean.}}
\label{tab:feature_perturb}

\setlength{\tabcolsep}{3pt}
\renewcommand{\arraystretch}{1.15}

\resizebox{\textwidth}{!}{%
\begin{tabular}{l*{11}{c}}
\toprule
\textbf{\revision{Dataset}}
& \multicolumn{11}{c}{\textbf{\revision{Perturbation Strength ($\epsilon$)}}} \\
\cmidrule(lr){2-12}
& \textbf{\revision{0.0}}
& \textbf{\revision{0.1}}
& \textbf{\revision{0.2}}
& \textbf{\revision{0.3}}
& \textbf{\revision{0.4}}
& \textbf{\revision{0.5}}
& \textbf{\revision{0.6}}
& \textbf{\revision{0.7}}
& \textbf{\revision{0.8}}
& \textbf{\revision{0.9}}
& \textbf{\revision{1.0}} \\
\midrule

\revision{BoT-IoT}
& \revision{$0.74\pm0.15$} & \revision{$0.74\pm0.15$} & \revision{$0.74\pm0.15$}
& \revision{$0.74\pm0.16$} & \revision{$0.72\pm0.17$} & \revision{$0.72\pm0.17$}
& \revision{$0.73\pm0.17$} & \revision{$0.73\pm0.17$} & \revision{$0.73\pm0.17$}
& \revision{$0.73\pm0.17$} & \revision{$0.73\pm0.17$} \\

\revision{NF-BoT-IoT}
& \revision{$0.80\pm0.05$} & \revision{$0.78\pm0.04$} & \revision{$0.73\pm0.06$}
& \revision{$0.69\pm0.07$} & \revision{$0.68\pm0.07$} & \revision{$0.66\pm0.02$}
& \revision{$0.65\pm0.02$} & \revision{$0.65\pm0.03$} & \revision{$0.62\pm0.04$}
& \revision{$0.59\pm0.07$} & \revision{$0.56\pm0.10$} \\

\revision{ToN-IoT}
& \revision{$1.00\pm0.00$} & \revision{$1.00\pm0.00$} & \revision{$1.00\pm0.00$}
& \revision{$1.00\pm0.00$} & \revision{$1.00\pm0.00$} & \revision{$1.00\pm0.00$}
& \revision{$1.00\pm0.00$} & \revision{$1.00\pm0.00$} & \revision{$0.99\pm0.01$}
& \revision{$0.98\pm0.03$} & \revision{$0.97\pm0.02$} \\

\revision{NF-ToN-IoT}
& \revision{$1.00\pm0.00$} & \revision{$1.00\pm0.00$} & \revision{$1.00\pm0.00$}
& \revision{$1.00\pm0.00$} & \revision{$0.96\pm0.05$} & \revision{$0.94\pm0.08$}
& \revision{$0.93\pm0.09$} & \revision{$0.92\pm0.09$} & \revision{$0.90\pm0.13$}
& \revision{$0.88\pm0.15$} & \revision{$0.87\pm0.18$} \\

\revision{IoTID20}
& \revision{$0.95\pm0.00$} & \revision{$0.95\pm0.00$} & \revision{$0.94\pm0.00$}
& \revision{$0.94\pm0.00$} & \revision{$0.93\pm0.01$} & \revision{$0.93\pm0.02$}
& \revision{$0.92\pm0.02$} & \revision{$0.89\pm0.05$} & \revision{$0.88\pm0.05$}
& \revision{$0.86\pm0.06$} & \revision{$0.85\pm0.07$} \\

\revision{UNSW-NB15}
& \revision{$0.98\pm0.00$} & \revision{$0.98\pm0.00$} & \revision{$0.98\pm0.00$}
& \revision{$0.98\pm0.00$} & \revision{$0.98\pm0.01$} & \revision{$0.97\pm0.01$}
& \revision{$0.95\pm0.01$} & \revision{$0.93\pm0.02$} & \revision{$0.92\pm0.02$}
& \revision{$0.88\pm0.02$} & \revision{$0.84\pm0.01$} \\

\revision{NF-UNSW-NB15}
& \revision{$0.92\pm0.00$} & \revision{$0.92\pm0.00$} & \revision{$0.93\pm0.00$}
& \revision{$0.93\pm0.01$} & \revision{$0.92\pm0.00$} & \revision{$0.92\pm0.00$}
& \revision{$0.93\pm0.01$} & \revision{$0.93\pm0.01$} & \revision{$0.92\pm0.01$}
& \revision{$0.93\pm0.02$} & \revision{$0.93\pm0.02$} \\

\revision{NF-CSE-CIC-IDS2018}
& \revision{$0.98\pm0.00$} & \revision{$0.97\pm0.01$} & \revision{$0.96\pm0.03$}
& \revision{$0.93\pm0.06$} & \revision{$0.93\pm0.04$} & \revision{$0.90\pm0.08$}
& \revision{$0.81\pm0.07$} & \revision{$0.81\pm0.07$} & \revision{$0.78\pm0.10$}
& \revision{$0.64\pm0.13$} & \revision{$0.62\pm0.16$} \\

\revision{NF-UNSW-NB15-v2}
& \revision{$0.98\pm0.00$} & \revision{$0.98\pm0.00$} & \revision{$0.98\pm0.00$}
& \revision{$0.98\pm0.00$} & \revision{$0.97\pm0.00$} & \revision{$0.97\pm0.00$}
& \revision{$0.97\pm0.00$} & \revision{$0.97\pm0.00$} & \revision{$0.97\pm0.00$}
& \revision{$0.97\pm0.00$} & \revision{$0.97\pm0.00$} \\

\bottomrule
\end{tabular}%
}
\end{table*}

\begin{table*}[t]
\centering
\caption{\revision{Robustness of tree-based classifiers on NF-UNSW-NB15
under feature obfuscation (mean $\pm$ standard deviation
over five runs).}}
\label{tab:tree_robustness}

\setlength{\tabcolsep}{5pt}
\renewcommand{\arraystretch}{1.15}
\small

\begin{tabular}{lcccccc}
\toprule
\textbf{\revision{Method}}
& \multicolumn{2}{c}{\revision{$\boldsymbol{\epsilon=0.0}$}}
& \multicolumn{2}{c}{\revision{$\boldsymbol{\epsilon=1.0}$}}
& \multicolumn{2}{c}{\textbf{\revision{Change ($\boldsymbol{\Delta}$)}}} \\
\cmidrule(lr){2-3}
\cmidrule(lr){4-5}
\cmidrule(lr){6-7}
& \textbf{\revision{Macro-F1}}
& \textbf{\revision{AUPRC}}
& \textbf{\revision{Macro-F1}}
& \textbf{\revision{AUPRC}}
& \revision{$\boldsymbol{\Delta}$\textbf{Macro-F1}}
& \revision{$\boldsymbol{\Delta}$\textbf{AUPRC}} \\
\midrule

\revision{Decision Tree}
& \revision{$0.94\pm0.00$} & \revision{$0.94\pm0.00$}
& \revision{$0.87\pm0.01$} & \revision{$0.82\pm0.01$}
& \revision{$-0.066$} & \revision{$-0.124$} \\

\revision{Extra Trees}
& \revision{$0.87\pm0.00$} & \revision{$0.81\pm0.01$}
& \revision{$0.88\pm0.01$} & \revision{$0.87\pm0.01$}
& \revision{$+0.005$} & \revision{$+0.058$} \\

\revision{LightGBM}
& \revision{$0.94\pm0.00$} & \revision{$0.95\pm0.00$}
& \revision{$0.83\pm0.05$} & \revision{$0.75\pm0.04$}
& \revision{$-0.110$} & \revision{$-0.206$} \\

\revision{Random Forest}
& \revision{$0.94\pm0.00$} & \revision{$0.95\pm0.00$}
& \revision{$0.91\pm0.00$} & \revision{$0.81\pm0.01$}
& \revision{$-0.030$} & \revision{$-0.140$} \\

\revision{XGBoost}
& \revision{$0.94\pm0.00$} & \revision{$0.95\pm0.00$}
& \revision{$0.80\pm0.07$} & \revision{$0.73\pm0.06$}
& \revision{$-0.132$} & \revision{$-0.221$} \\

\bottomrule
\end{tabular}
\end{table*}

\begin{table}[t]
\centering
\caption{\revision{Performance of EGAT-KAN under topology perturbation (edge shuffling). Reported values are macro-averaged F1 scores over five random seeds (mean $\pm$ standard deviation).}}

\label{tab:edge_shuffle}
\begin{tabular}{lcc}
\toprule
\textbf{\revision{Dataset}} & \textbf{\revision{Original F1}} & \textbf{\revision{Shuffled Edges F1}} \\
\midrule
\revision{BoT-IoT}                & \revision{0.74 $\pm$0.15} & \revision{0.43 $\pm$0.06} \\
\revision{NF-BoT-IoT}             & \revision{0.80 $\pm$0.05} &  \revision{0.64 $\pm$0.06}\\
\revision{ToN-IoT}                & \revision{1.00 $\pm$0.00}  &  \revision{0.55 $\pm$0.05}\\
\revision{NF-ToN-IoT}             & \revision{1.00 $\pm$0.00} &  \revision{0.54 $\pm$0.02}\\
\revision{IoTID20}            & \revision{0.95 $\pm$0.00} &  \revision{0.84 $\pm$0.01}\\
\revision{UNSW-NB15}              &  \revision{0.98 $\pm$0.00} &  \revision{0.93 $\pm$0.05}\\
\revision{NF-UNSW-NB15}           & \revision{0.92 $\pm$0.00} &  \revision{0.50 $\pm$0.01}\\
\revision{NF-CSE-CIC-IDS2018}    & \revision{0.98 $\pm$0.00} &  \revision{0.53 $\pm$0.03}\\
\revision{NF-UNSW-NB15-v2}        & \revision{0.98 $\pm$0.00} & \revision{0.59 $\pm$0.12}  \\
\bottomrule
\end{tabular}
\end{table}

\revision{As shown in Table~\ref{tab:feature_perturb}, EGAT-KAN exhibits varying robustness across datasets. On ToN-IoT, macro-F1 decreases only from $1.00$ to $0.97$ as $\epsilon$ increases to $1.0$, while NF-UNSW-NB15 maintains approximately $0.92$-$0.93$ throughout the experiment. Conversely, macro-F1 decreases from $0.80$ to $0.56$ on NF-BoT-IoT and from $0.98$ to $0.62$ on NF-CSE-CIC-IDS2018. These results demonstrate that EGAT-KAN can maintain detection performance under selected feature modifications in some settings, but its robustness is not uniform across datasets.}

\begin{table}[t]
\centering
\caption{\revision{Changes in macro-F1 under feature and topology perturbations. $\Delta P$ denotes the difference between macro-F1 at $\epsilon=1.0$ and $\epsilon=0.0$, while $\Delta S$ denotes the difference between shuffled and original graph performance. Negative values indicate performance degradation.}}
\label{tab:delta_comparison}
\setlength{\tabcolsep}{8pt}
\renewcommand{\arraystretch}{1.1}

\begin{tabular}{lcc}
\toprule
\textbf{\revision{Dataset}}
& \revision{$\boldsymbol{\Delta P}$}
& \revision{$\boldsymbol{\Delta S}$} \\
\midrule
\revision{BoT-IoT}             & \revision{$-0.01$} & \revision{$-0.31$} \\
\revision{NF-BoT-IoT}          & \revision{$-0.24$} & \revision{$-0.16$} \\
\revision{ToN-IoT}             & \revision{$-0.03$} & \revision{$-0.45$} \\
\revision{NF-ToN-IoT}          & \revision{$-0.13$} & \revision{$-0.46$} \\
\revision{IoTID20}             & \revision{$-0.10$} & \revision{$-0.11$} \\
\revision{UNSW-NB15}           & \revision{$-0.14$} & \revision{$-0.05$} \\
\revision{NF-UNSW-NB15}        & \revision{$+0.01$} & \revision{$-0.42$} \\
\revision{NF-CSE-CIC-IDS2018} & \revision{$-0.36$} & \revision{$-0.45$} \\
\revision{NF-UNSW-NB15-v2}     & \revision{$-0.01$} & \revision{$-0.39$} \\
\bottomrule
\end{tabular}
\end{table}

\revision{\subsection{Comparison With Tabular Classifiers Under Feature Obfuscation}}

\revision{To examine whether graph-based modeling offers additional benefits over individual flow classification, we compare EGAT-KAN with five tree-based methods: Decision Tree, Extra Trees, Random Forest, LightGBM, and XGBoost. The experiment is conducted on NF-UNSW-NB15 using the same selected-feature perturbation strategy. Unlike EGAT-KAN, the tabular classifiers make predictions using individual flow-feature vectors without explicitly incorporating other communications associated with the same endpoints.}

\begin{table*}[t]
\centering
\caption{Model complexity and computational efficiency across nine datasets. Inference time and throughput are measured on the complete test graph using CPU execution.}
\label{tab:param_modelsize}
\resizebox{\textwidth}{!}{
\begin{tabular}{lccccccccc}
\toprule
\textbf{Method} & \textbf{BoT-IoT} & \textbf{NF-BoT-IoT} & \textbf{ToN-IoT} & \textbf{NF-ToN-IoT} & \textbf{IoTID20} &
\textbf{UNSW-NB15} & \textbf{NF-UNSW-NB15} & \textbf{NF-CSE-CIC-IDS2018} & \textbf{NF-UNSW-NB15-v2} \\
\hline
\multicolumn{9}{l}{\textbf{(a) Trainable Parameters}} \\
\midrule
EGAT-KAN (Ours) & 5,664 & 5,280 & 6,304 & 5,280 & 14,112 & 9,376 & 5,280 & 5,280 & 9,248 \\
NE-GConv~\cite{altaf2023ne} & 12,545 & 12,257 & 13,025 & 12,257 & 18,881 & 15,329 & 12,257 & 12,257 & 15,233 \\
EMA-IDS~\cite{deng2025edge} & 13,325 & 13,130 & 13,650 & 13,130 & 17,615 & 15,210 & 13,130 & 13,130 & 15,145 \\
E-GraphSAGE~\cite{lo2022graphsage} & 71,937 & 70,401 & 74,497 & 70,401 & 105,729 & 86,785 & 70,401 & 70,401 & 86,273 \\

\midrule
\multicolumn{9}{l}{\textbf{(b) Model Size (MB)}} \\
\hline
EGAT-KAN (Ours) & 0.03 & 0.03 & 0.04 & 0.03 & 0.06 & 0.05 & 0.03 & 0.03 & 0.05 \\
NE-GConv~\cite{altaf2023ne} & 0.05 & 0.05 & 0.05 & 0.05 & 0.07 & 0.06 & 0.05 & 0.05 & 0.06 \\
EMA-IDS~\cite{deng2025edge} & 0.05 & 0.05 & 0.05 & 0.05 & 	0.07 & 0.06 & 0.05 & 0.05 & 0.06 \\
E-GraphSAGE~\cite{lo2022graphsage} & 0.27  & 0.27 & 0.28 & 0.27 & 0.40 & 0.33 & 0.27 & 0.27 & 0.33 \\

\midrule
\multicolumn{9}{l}{\textbf{\revision{(c) Inference Throughput (flows/s)}}} \\
\hline
\revision{EGAT-KAN (Ours)} & \revision{27,130} & \revision{52,952} & \revision{55,515} & \revision{55,022} & \revision{53,468} & \revision{55,884} & \revision{55,645} & \revision{56,493} & \revision{55,454} \\
\revision{NE-GConv~\cite{altaf2023ne}} & \revision{1,105,205} & \revision{1,209,171} & \revision{2,086,733} & \revision{1,249,103} & \revision{1,252,845} & \revision{1,316,272} & \revision{1,374,868} & \revision{1,325,694} & \revision{1,209,371} \\
\revision{EMA-IDS~\cite{deng2025edge}} & \revision{974,348} & \revision{1,010,005} & \revision{839,696} & \revision{943,591} & \revision{928,836} & \revision{1,299,649} & \revision{1,414,288} & \revision{822,304} & \revision{1,290,804} \\
\revision{E-GraphSAGE~\cite{lo2022graphsage}} & \revision{1,409,135}	  & \revision{1,299,453} & \revision{1,177,865} & \revision{1,290,924} & \revision{1,009,859} & \revision{1,302,130} & \revision{1,483,613}	 & \revision{1,362,034} & \revision{1,298,084} \\

\midrule
\multicolumn{9}{l}{\textbf{(d) Average Training Time/Epoch (s)}} \\
\hline
EGAT-KAN (Ours) & 7.22 & 1.23 & 0.72 & 2.63 & 1.30 & 4.84 & 3.06 & 16.18 & 4.59 \\
NE-GConv~\cite{altaf2023ne} & 1.40 & 0.20 & 0.09 & 0.27 & 0.22 & 0.31 & 0.21 & 1.53 & 0.36 \\
EMA-IDS~\cite{deng2025edge} & 1.53 & 0.25 & 0.14 & 0.45 & 	0.37 & 0.44 & 0.35 & 2.22 & 0.47 \\
E-GraphSAGE~\cite{lo2022graphsage} & 1.70  & 0.23 & 0.10 & 0.34 & 0.28 & 0.41 & 0.29 & 2.04 & 0.19 \\

\midrule
\multicolumn{9}{l}{\textbf{\revision{(e) Inference Time (s)}}} \\
\hline
\revision{EGAT-KAN (Ours)} & \revision{20.34} & \revision{1.70} & \revision{1.25} & \revision{3.77} & \revision{1.76} & \revision{6.82} & \revision{4.37} & \revision{22.28}	 & \revision{6.47} \\
\revision{NE-GConv~\cite{altaf2023ne}} & \revision{0.50} & \revision{0.07} & \revision{0.03} & \revision{0.17} & \revision{0.08} & \revision{0.29} & \revision{0.18} & \revision{0.95} & \revision{0.30} \\
\revision{EMA-IDS~\cite{deng2025edge}} & \revision{0.56} & \revision{0.09} & \revision{0.08} & \revision{0.22} & 	\revision{0.10} & \revision{0.29} & \revision{0.17} & \revision{1.53} & \revision{0.28} \\
\revision{E-GraphSAGE~\cite{lo2022graphsage}} & \revision{0.40} & \revision{0.07} & \revision{0.06} & \revision{0.16} & \revision{0.09} & \revision{0.29} & \revision{0.16} & \revision{0.92} & \revision{0.28} \\

\bottomrule
\end{tabular}
}
\end{table*}
\revision{Table~\ref{tab:tree_robustness} shows that the tree-based methods achieve highly competitive performance under clean conditions. Decision Tree, LightGBM, Random Forest, and XGBoost obtain approximately $0.94$ macro-F1, compared with $0.92$ for EGAT-KAN. However, their performance becomes more sensitive to feature modifications. At $\epsilon=1.0$, macro-F1 decreases to $0.87$ for Decision Tree, $0.83$ for LightGBM, $0.91$ for Random Forest, and $0.80$ for XGBoost, whereas EGAT-KAN maintains $0.93$. The AUPRC values of these tabular methods also decline, particularly for LightGBM and XGBoost, while Extra Trees remains comparatively stable.}

\revision{These findings suggest that incorporating communication context may provide useful complementary information when selected flow attributes become less discriminative. While tabular classifiers depend on the features of each individual flow, EGAT-KAN additionally uses endpoint representations obtained by aggregating associated communications. Consequently, modifying a subset of a flow's attributes does not necessarily eliminate other information available through the graph. The observed robustness may therefore reflect the combined contribution of communication context and the remaining flow attributes.}

\subsection{Sensitivity to Graph Topology Perturbation}

\revision{To further examine the influence of communication relationships, we evaluate EGAT-KAN after randomly reassigning edge endpoints while retaining the original edge attributes and classification labels. This intervention disrupts the association between network flows and communicating endpoints, allowing us to assess the sensitivity of learned representations to graph organization.}

\revision{Table~\ref{tab:edge_shuffle} shows substantial degradation on several datasets. Macro-F1 decreases from $1.00$ to $0.55$ on ToN-IoT, from $1.00$ to $0.54$ on NF-ToN-IoT, and from $0.92$ to $0.50$ on NF-UNSW-NB15. In comparison, UNSW-NB15 exhibits a smaller decrease from $0.98$ to $0.93$. These results indicate that endpoint-associated traffic aggregation contributes to EGAT-KAN's predictions, although the magnitude of its influence varies across datasets. Since random endpoint reassignment can also change neighborhood composition and node-degree distributions, the observed degradation should be interpreted as sensitivity to graph organization rather than evidence that topology alone determines attack labels.}

\revision{\subsection{Discussion of Feature and Structural Dependence}}

\revision{Table~\ref{tab:delta_comparison} summarizes the changes in macro-F1 under feature and topology perturbations. The results reveal distinct patterns of sensitivity. On NF-UNSW-NB15, feature obfuscation produces only a small change ($\Delta P=+0.01$), whereas topology perturbation causes a substantial reduction ($\Delta S=-0.42$). Conversely, UNSW-NB15 exhibits a larger reduction under feature perturbation ($\Delta P=-0.14$) than under topology perturbation ($\Delta S=-0.05$). This variation indicates that the relative importance of individual traffic attributes and endpoint-associated communication context differs across datasets.}

\revision{Overall, the experiments suggest that graph-based aggregation can provide complementary information when selected malicious flow attributes are modified toward benign reference values. However, the substantial feature-perturbation degradation observed on some datasets demonstrates that graph structure does not universally compensate for changes in traffic statistics. EGAT-KAN therefore benefits from combining flow-level attributes with communication context, rather than relying exclusively on either information source.}

\section{Complexity Analysis}

Table~\ref{tab:param_modelsize} compares the trainable parameters, model size, average training time per epoch, \revision{inference latency, and throughput of EGAT-KAN with the graph-based baselines. Inference measurements are performed on complete test graphs using CPU execution. EGAT-KAN consistently requires fewer parameters and less model storage than the compared methods. However, its spline-based KAN operations introduce additional computational overhead, consistent with the characteristics of KANs discussed in~\cite{liu2024kan}. This results in longer training and inference times, reflecting a trade-off between detection performance, model compactness, and computational efficiency.}

\revision{Let $n$ and $m$ denote the numbers of nodes and edges, $d$ and $e$ the node and edge-feature dimensions, $h$ the hidden dimension, and $G$ and $k$ the KAN grid size and spline order, respectively. Node projections are computed for each edge endpoint, requiring $\mathcal{O}(mdh)$ operations, while edge-feature projections require $\mathcal{O}(meh)$. The two KAN modules map $3h$ inputs to scalar outputs, with a combined cost of $\mathcal{O}(mh(G+k))$. Attention aggregation and endpoint transformation require $\mathcal{O}(mh)$ and $\mathcal{O}(nh^2)$, respectively. The resulting forward-pass complexity is $\mathcal{O}\left(mdh+meh+mh(G+k)+nh^2\right)$}.

\revision{For IoT network security, EGAT-KAN provides a graph-based approach to analyzing communication flows at the network level, making gateway and edge-server monitoring relevant deployment scenarios. Its compact model footprint reduces storage requirements, while CPU-based evaluation demonstrates full-graph inference throughput of 27,130--56,493 flows/s across the evaluated datasets. These measurements characterize computational performance on the tested hardware rather than on resource-constrained IoT devices. Further optimization and evaluation under deployment-specific workloads would help establish its practical suitability for continuous IoT traffic monitoring.}

\section{Conclusion}

This paper presented EGAT-KAN, an edge-aware graph attention framework \revision{that integrates Kolmogorov-Arnold Networks into attention scoring and flow classification} for IoT intrusion detection. By representing network traffic as a \revision{directed} multi-edge graph, the \revision{framework preserves individual flow characteristics while incorporating communication context through shared endpoints. Evaluation across diverse intrusion detection benchmarks demonstrates the potential of this formulation for identifying malicious traffic beyond isolated flow-level observations. The robustness analysis further highlights the complementary roles of traffic attributes and graph organization, with their relative influence varying across network environments. These findings underscore the importance of considering both the properties of individual flows and their communication context when designing intrusion detection systems. Future work will explore federated learning for collaborative intrusion detection across distributed IoT environments, resilience against adaptive evasion strategies, and computationally efficient optimization for resource-constrained deployments.}

\bibliographystyle{IEEEtran}
\balance
\bibliography{ref}

@article{sarhan2022towards,
  title={{Towards a standard feature set for network intrusion detection system datasets}},
  author={Sarhan, Mohanad and Layeghy, Siamak and Portmann, Marius},
  journal={Mobile networks and applications},
  volume={27},
  number={1},
  pages={357--370},
  year={2022},
  publisher={Springer}
}

@article{rajendran2019detection,
  title={{Detection of DoS attacks in cloud networks using intelligent rule based classification system}},
  author={Rajendran, Rakesh and Santhosh Kumar, SVN and Palanichamy, Yogesh and Arputharaj, Kannan},
  journal={Cluster Computing},
  volume={22},
  number={Suppl 1},
  pages={423--434},
  year={2019},
  publisher={Springer}
}

@article{altaf2023new,
  title={{A new concatenated multigraph neural network for iot intrusion detection}},
  author={Altaf, Tanzeela and Wang, Xu and Ni, Wei and Yu, Guangsheng and Liu, Ren Ping and Braun, Robin},
  journal={Internet of Things},
  volume={22},
  pages={100818},
  year={2023},
  publisher={Elsevier}
}

@inproceedings{lo2022graphsage,
  title={{E-graphsage: A graph neural network based intrusion detection system for iot}},
  author={Lo, Wai Weng and Layeghy, Siamak and Sarhan, Mohanad and Gallagher, Marcus and Portmann, Marius},
  booktitle={NOMS 2022-2022 IEEE/IFIP Network Operations and Management Symposium},
  pages={1--9},
  year={2022},
  organization={IEEE}
}

@article{altaf2023ne,
  title={{NE-GConv: A lightweight node edge graph convolutional network for intrusion detection}},
  author={Altaf, Tanzeela and Wang, Xu and Ni, Wei and Liu, Ren Ping and Braun, Robin},
  journal={Computers \& Security},
  volume={130},
  pages={103285},
  year={2023},
  publisher={Elsevier}
}

@inproceedings{
fang2025kaa,
title={{KAA: Kolmogorov-Arnold Attention for Enhancing Attentive Graph Neural Networks}},
author={Taoran Fang and Tianhong Gao and Chunping Wang and Yihao Shang and Wei Chow and Lei Chen and Yang Yang},
booktitle={The Thirteenth International Conference on Learning Representations},
year={2025}
}

@article{deng2025edge,
  title={{Edge-featured multi-hop attention graph neural network for intrusion detection system}},
  author={Deng, Ping and Huang, Yong},
  journal={Computers \& Security},
  volume={148},
  pages={104132},
  year={2025},
  publisher={Elsevier}
}

@article{ahmad2021network,
  title={{Network intrusion detection system: A systematic study of machine learning and deep learning approaches}},
  author={Ahmad, Zeeshan and Shahid Khan, Adnan and Wai Shiang, Cheah and Abdullah, Johari and Ahmad, Farhan},
  journal={Transactions on Emerging Telecommunications Technologies},
  volume={32},
  number={1},
  pages={e4150},
  year={2021},
  publisher={Wiley Online Library}
}

@inproceedings{
liu2024kan,
title={{KAN}: Kolmogorov{\textendash}Arnold Networks},
author={Ziming Liu and Yixuan Wang and Sachin Vaidya and Fabian Ruehle and James Halverson and Marin Soljacic and Thomas Y. Hou and Max Tegmark},
booktitle={The Thirteenth International Conference on Learning Representations},
year={2025}
}

@article{kiamari2024gkan,
  title={{GKAN: Graph Kolmogorov-Arnold Networks}},
  author={Kiamari, Mehrdad and Kiamari, Mohammad and Krishnamachari, Bhaskar},
  journal={arXiv preprint arXiv:2406.06470},
  year={2024}
}

@inproceedings{sarhan2021netflow,
  title={{Netflow datasets for machine learning-based network intrusion detection systems}},
  author={Sarhan, Mohanad and Layeghy, Siamak and Moustafa, Nour and Portmann, Marius},
  booktitle={Big Data Technologies and Applications: 10th EAI International Conference, BDTA 2020, and 13th EAI International Conference on Wireless Internet, WiCON 2020, Virtual Event, December 11, 2020, Proceedings 10},
  pages={117--135},
  year={2021},
  organization={Springer}
}

@inproceedings{
velickovic2017graph,
title={{Graph Attention Networks}},
author={Petar Veličković and Guillem Cucurull and Arantxa Casanova and Adriana Romero and Pietro Liò and Yoshua Bengio},
booktitle={International Conference on Learning Representations},
year={2018}
}

@article{moustafa2021new,
  title={{A new distributed architecture for evaluating AI-based security systems at the edge: Network TON\_IoT datasets}},
  author={Moustafa, Nour},
  journal={Sustainable Cities and Society},
  volume={72},
  pages={102994},
  year={2021},
  publisher={Elsevier}
}

@INPROCEEDINGS{7348942,
  author={Moustafa, Nour and Slay, Jill},
  booktitle={2015 Military Communications and Information Systems Conference (MilCIS)}, 
  title={{UNSW-NB15: a comprehensive data set for network intrusion detection systems (UNSW-NB15 network data set)}}, 
  year={2015},
  volume={},
  number={},
  pages={1-6},
  doi={10.1109/MilCIS.2015.7348942}}

@article{wu2020network,
  title={Network attacks detection methods based on deep learning techniques: a survey},
  author={Wu, Yirui and Wei, Dabao and Feng, Jun},
  journal={Security and Communication Networks},
  volume={2020},
  number={1},
  pages={8872923},
  year={2020},
  publisher={Wiley Online Library}
}

@ARTICLE{wu2020comprehensive,
  author={Wu, Zonghan and Pan, Shirui and Chen, Fengwen and Long, Guodong and Zhang, Chengqi and Yu, Philip S.},
  journal={IEEE Transactions on Neural Networks and Learning Systems}, 
  title={{A Comprehensive Survey on Graph Neural Networks}}, 
  year={2021},
  volume={32},
  number={1},
  pages={4-24},
  doi={10.1109/TNNLS.2020.2978386}}

@ARTICLE{zhou2021hierarchical,
  author={Zhou, Xiaokang and Liang, Wei and Li, Weimin and Yan, Ke and Shimizu, Shohei and Wang, Kevin I-Kai},
  journal={IEEE Internet of Things Journal}, 
  title={{Hierarchical Adversarial Attacks Against Graph-Neural-Network-Based IoT Network Intrusion Detection System}}, 
  year={2022},
  volume={9},
  number={12},
  pages={9310-9319},
  doi={10.1109/JIOT.2021.3130434}}

@article{liao2013intrusion,
  title={{Intrusion detection system: A comprehensive review}},
  author={Liao, Hung-Jen and Lin, Chun-Hung Richard and Lin, Ying-Chih and Tung, Kuang-Yuan},
  journal={Journal of network and computer applications},
  volume={36},
  number={1},
  pages={16--24},
  year={2013},
  publisher={Elsevier}
}

@article{koroniotis2019towards,
  title={{Towards the development of realistic botnet dataset in the internet of things for network forensic analytics: Bot-iot dataset}},
  author={Koroniotis, Nickolaos and Moustafa, Nour and Sitnikova, Elena and Turnbull, Benjamin},
  journal={Future Generation Computer Systems},
  volume={100},
  pages={779--796},
  year={2019},
  publisher={Elsevier}
}

@article{rajasegarar2010centered,
  title={{Centered hyperspherical and hyperellipsoidal one-class support vector machines for anomaly detection in sensor networks}},
  author={Rajasegarar, Sutharshan and Leckie, Christopher and Bezdek, James C and Palaniswami, Marimuthu},
  journal={IEEE Transactions on Information Forensics and Security},
  volume={5},
  number={3},
  pages={518--533},
  year={2010},
  publisher={IEEE}
}

@article{10.1145/3588771,
author = {King, Isaiah J. and Huang, H. Howie},
title = {{Euler: Detecting Network Lateral Movement via Scalable Temporal Link Prediction}},
year = {2023},
issue_date = {August 2023},
publisher = {Association for Computing Machinery},
address = {New York, NY, USA},
volume = {26},
number = {3},
issn = {2471-2566},
doi = {10.1145/3588771},
journal = {ACM Trans. Priv. Secur.},
month = jun,
articleno = {35},
numpages = {36}
}

@inproceedings{khoury2024jbeil,
  title={{Jbeil: Temporal graph-based inductive learning to infer lateral movement in evolving enterprise networks}},
  author={Khoury, Joseph and Klisura, {\DJ}or{\dj}e and Zanddizari, Hadi and Parra, Gonzalo De La Torre and Najafirad, Peyman and Bou-Harb, Elias},
  booktitle={2024 IEEE Symposium on Security and Privacy (SP)},
  pages={3644--3660},
  year={2024},
  organization={IEEE},
  doi={10.1109/SP54263.2024.00009}
}

@ARTICLE{9311132,
  author={Qiu, Han and Dong, Tian and Zhang, Tianwei and Lu, Jialiang and Memmi, Gerard and Qiu, Meikang},
  journal={IEEE Internet of Things Journal}, 
  title={{Adversarial Attacks Against Network Intrusion Detection in IoT Systems}}, 
  year={2021},
  volume={8},
  number={13},
  pages={10327-10335},
  doi={10.1109/JIOT.2020.3048038}}

@ARTICLE{9585043,
  author={Li, Ruoyu and Li, Qing and Zhou, Jianer and Jiang, Yong},
  journal={IEEE Internet of Things Journal}, 
  title={{ADRIoT: An Edge-Assisted Anomaly Detection Framework Against IoT-Based Network Attacks}}, 
  year={2022},
  volume={9},
  number={13},
  pages={10576-10587},
  doi={10.1109/JIOT.2021.3122148}}

@ARTICLE{10283893,
  author={Al-Fawa’reh, Mohammad and Abu-Khalaf, Jumana and Szewczyk, Patryk and Kang, James Jin},
  journal={IEEE Internet of Things Journal}, 
  title={{MalBoT-DRL: Malware Botnet Detection Using Deep Reinforcement Learning in IoT Networks}}, 
  year={2024},
  volume={11},
  number={6},
  pages={9610-9629},
  doi={10.1109/JIOT.2023.3324053}}

@ARTICLE{9090824,
  author={Jia, Yizhen and Zhong, Fangtian and Alrawais, Arwa and Gong, Bei and Cheng, Xiuzhen},
  journal={IEEE Internet of Things Journal}, 
  title={{FlowGuard: An Intelligent Edge Defense Mechanism Against IoT DDoS Attacks}}, 
  year={2020},
  volume={7},
  number={10},
  pages={9552-9562},
  doi={10.1109/JIOT.2020.2993782}}

@ARTICLE{9471816,
  author={Wu, Yulei and Dai, Hong-Ning and Tang, Haina},
  journal={IEEE Internet of Things Journal}, 
  title={{Graph Neural Networks for Anomaly Detection in Industrial Internet of Things}}, 
  year={2022},
  volume={9},
  number={12},
  pages={9214-9231},
  doi={10.1109/JIOT.2021.3094295}}

@InProceedings{10.1007/978-3-030-47358-7_52,
author="Ullah, Imtiaz
and Mahmoud, Qusay H.",
editor="Goutte, Cyril
and Zhu, Xiaodan",
title={{A Scheme for Generating a Dataset for Anomalous Activity Detection in IoT Networks}},
booktitle="Advances in Artificial Intelligence",
year="2020",
publisher="Springer International Publishing",
address="Cham",
pages="508--520",
isbn="978-3-030-47358-7"
}

@article{XU2024110495,
title = {Applying self-supervised learning to network intrusion detection for network flows with graph neural network},
journal = {Computer Networks},
volume = {248},
pages = {110495},
year = {2024},
issn = {1389-1286},
doi = {https://doi.org/10.1016/j.comnet.2024.110495},
url = {https://www.sciencedirect.com/science/article/pii/S138912862400327X},
author = {Renjie Xu and Guangwei Wu and Weiping Wang and Xing Gao and An He and Zhengpeng Zhang}
}

@article{wu2025graph,
  title={{Graph attention and Kolmogorov--Arnold network based smart grids intrusion detection}},
  author={Wu, Ying and Zang, Zhiyuan and Zou, Xitao and Luo, Wentao and Bai, Ning and Xiang, Yi and Li, Weiwei and Dong, Wei},
  journal={Scientific Reports},
  volume={15},
  number={1},
  pages={8648},
  year={2025},
  publisher={Nature Publishing Group UK, London}
}

@InProceedings{Gong_2019_CVPR,
author = {Gong, Liyu and Cheng, Qiang},
title = {{Exploiting Edge Features for Graph Neural Networks}},
booktitle = {Proceedings of the IEEE/CVF Conference on Computer Vision and Pattern Recognition (CVPR)},
month = {June},
year = {2019}
}

@INPROCEEDINGS{11670025,
  author={Chaudhary, Devashish and Rajasegarar, Sutharshan and Pokhrel, Shiva Raj},
  booktitle={2026 IEEE International Conference on Web Services (ICWS)}, 
  title={{TRUEdge: Faithful Edge-Aware Graph Learning for Intrusion Detection}}, 
  year={2026},
  volume={},
  number={},
  pages={1-7},
  doi={10.1109/ICWS72778.2026.00036}}

\end{document}